\documentclass[twocolumn,amsmath,amssymb,aps,prb]{revtex4-2}
\usepackage{graphicx}
\usepackage{hyperref}
\usepackage{xcolor}
\usepackage{multirow}
\usepackage{bm}

\begin{document}

\title{Crystallization, melting and superfluidity of charged bosonic complexes\\ in semiconductor bilayers near metals}

\author{Igor V. Bondarev}\email{ibondarev@nccu.edu}
\affiliation{Department of Mathematics and Physics, North Carolina Central University, Durham, NC 27707, USA}

\author{David W. Snoke}
\affiliation{Department of Physics and Astronomy, University of Pittsburgh, Pittsburgh, PA 15218, USA}


\begin{abstract}
We present a theoretical study of the interplay between Wigner crystallization and superfluidity for compound doubly-charged bosonic electron-hole complexes---the quaternions recently observed and analyzed experimentally in transition-metal-dichalcogenide homobilayers placed in close proximity to a metallic surface. We identify the crystal-liquid phase transition by directly calculating the melting surface across experimentally relevant quaternion sheet densities and bilayer thicknesses, followed by an analysis of quaternion superfluidity in the vicinity of the Wigner crystal melting transition. Our theory points to high-temperature quaternion superfluidity---and, consequently, quaternion superconductivity under an applied external voltage---as a plausible scenario. We conclude that bosonic quaternion complexes in metal-proximal semiconductor bilayers offer a novel experimental platform for exploring unconventional, light-induced, high-temperature superconductivity.
\end{abstract}

\maketitle

\section{Introduction}

Laser excited quasi-two-dimensional (2D) heterostructures of transition metal dichalcogenides (TMDCs) have been shown to allow for quite a few higher-order excitonic bound states such as trions (singly charged excitons), biexcitons (neutral excitonic molecules), charged biexcitons, and more~\cite{Ross2013,Heinz2014,Korn2015,SuFeiShi2018,Luis2019,BondVlad2018,Liu2021,Bond2021,Pan2021,ZSun2021,XSun2022,Crooker2024}. Such a large variety of coupled electron-hole quasiparticle excitations opens the door to a variety of new laser-driven phenomena in these systems, including metal-insulator transitions, Bose-Einstein condensation (BEC), superfluidity, and even unconventional (light-induced) superconductivity~\cite{DasSarma2006,LMa2021,BondLoz2022,Malic2024,QWan2026}. The latter requires like-charge fermion pairing to create boson quasiparticles, for which quite a few mechanisms have been proposed~\cite{LozovikYudson1976,VCrepel2022,Schmidt2024,Kavokin2023}, but none has been clearly demonstrated experimentally.

Recently~\cite{ZSun2021,QWan2026}, a doubly charged bosonic exciton complex was reported experimentally in laser excited bilayer TMDCs in accord with theory predictions—the quaternion, a tightly bound four-fermion complex of a free charge carrier in the top layer coupled to a like-charge trion in the bottom layer. While one might expect that the excess Coulomb repulsion would make this complex unstable, an original proposal by Yudson~\cite{Yudson1996} was used to place the entire heterostructure near a metallic surface, as illustrated in Fig.1. In this case, external optical radiation creates an exciton (a neutral boson composed of two oppositely charged fermions, an electron and a hole) that couples two other like-charge fermions (electrons or holes) into a metastable pair, while the metal screens out much of the repulsion between the like charges in this four-fermion (quaternion) system.

A theoretical framework was developed to explain stability and experimental observations of photoluminescence (PL) features~\cite{ZSun2021}, including the peculiarities of the Zeeman effect for quaternions in perpendicular magnetostatic field~\cite{QWan2026}. Using the group theoretical analysis and spin-Hamiltonian formalism, the quaternion ground state was shown to be a spin-triplet, exhibiting a quadratic magnetic field shift similar to that known for the para-hydrogen atom~\cite{Feynman}. As such 'vector' bosons carry two net charges, their BEC would be a charged superfluid and so also a Schafroth superconductor~\cite{Schafroth1954}. The BEC–BCS crossover theory implies that a charged Bose–Einstein superfluid is automatically a superconductor~\cite{Rangeria1995,Snoke2020}. 

In addition to the prospective laser-driven superfluidity and superconductivity of bosonic quaternion excitations, another fascinating possibility for quaternions is that they could form a bosonic Wigner crystal. Such a light-induced quasiparticle crystal would be an ‘atom-like’ supersolid inside of the crystalline material. Wigner crystallization is controlled by the ratio of the Coulomb repulsion energy to the average single-particle kinetic energy of an ensemble of charge carriers~\cite{PF1974,BondNL2026}. Due to the double charge and quadruple mass as compared to electrons, this ratio is significantly greater for quaternions, suggesting higher crystallization temperature than $T_c\!\sim\!10$~K reported for electrons in monolayer TMDCs~\cite{Smolenski2021}. Higher crystallization (or melting, $T_m$) temperature implies higher $T$ of the Wigner solid-liquid phase transition, in which case one could expect high-$T$ superfluidity and light-induced superconductivity of quaternions as well. 

\begin{figure}[t]
	\hskip-0.1cm\includegraphics[width=0.49\textwidth]{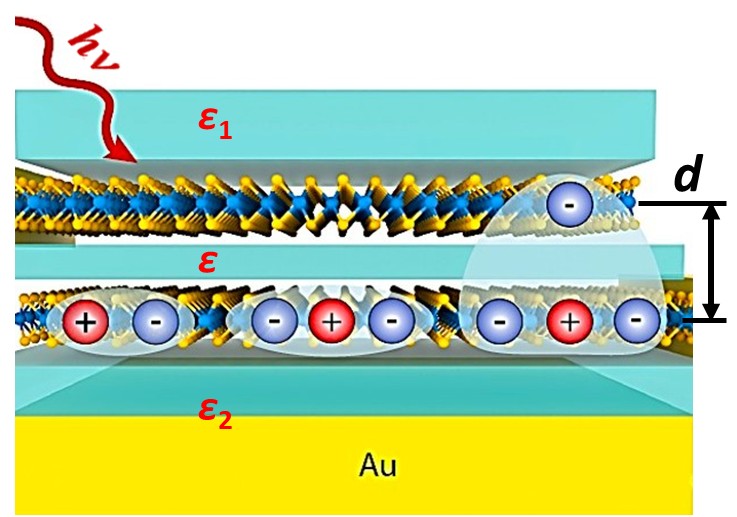}
	\caption{Comparative schematic of selected electron-hole complexes (intralayer exciton, negative intralayer trion, and negative quaternion—left to right) in a homobilayer TMDC system encapsulated in \(h\)-BN and deposited on a flat Au surface.}
	\label{fig1}
\end{figure}

In the following, we explore these possibilities theoretically starting with the Wigner crystallization effect for quaternions. By calculating the actual melting surface, we identify the crystal-liquid phase transition in the experimental parameter space of quaternion sheet density $n$ and bilayer thickness $d$ (Fig.~\ref{fig1}). As quaternions are compound bosons, their in-plane and out-of-plane dipole-dipole coupling (sketched in Fig.~\ref{fig2}) is accounted for as well. To proceed further, we utilize the Bogoliubov canonical transformation Ansatz~\cite{Bogoliubov}, whereby the inter-particle interactions in many-particle systems are taken into consideration by transforming the original Hamiltonian of interacting particles to the diagonal form representative of the non-interacting ('dressed') quasiparticle system, for which non-interacting boson (or fermion) distribution functions can be used. 

We show that for $n\!\sim\!10^{11}\,$cm$^{-2}$ at melting, the quaternion quasiparticle dispersion fulfills the Landau superfluidity criterion~\cite{LandauStatPhys}, and at $n\!\approx\!3\!\times\!10^{11}\,$cm$^{-2}$ the quaternion Wigner crystal melting temperature $T_m\!\approx\!300\,$K. With quaternion binding energy being of the same order as that of intralayer trions~\cite{ZSun2021} and typical room-$T$ thermal fluctuation energies in 2D materials not exceeding $10\,$meV~\cite{Balandin}, this makes high-$T$ supefluidity of quaternions a quite plausible scenario. We conclude that the quaternion complexes in semiconductor bilayers near metals open the door to a new promising field of experimental research, with the real possibility of discovering a non-BCS type, light-induced, high-$T$ superconductivity.

\section{Wigner crystallization of charged bosons}
As first formulated by Platzman and Fukuyama (PF) for electrons (fermions)~\cite{PF1974}, an ensemble of repulsively interacting particles (or quasiparticles) is expected to form a Wigner crystal lattice when its average pair potential interaction energy $\langle V\rangle$ exceeds the average kinetic energy per particle $\langle K\rangle$. Then, the ratio $\Gamma_0\!=\!\langle V\rangle/\langle K\rangle\!>\!1$ represents the phase diagram (melting surface) of the process if $\Gamma_0$ is known. The PF model describes an idealized 2D electron gas system, free-standing in air, where $\langle V\rangle\!=\!e^2/\langle\rho\rangle\!=\!e^2\sqrt{\pi n}$ with $n$ being the 2D electron density defined by mean in-plane inter-electron distance $\langle\rho\rangle$ through the constraint $\pi\langle\rho\rangle^2\!=\!1/n$. While both liquids and solids are known to support longitudinal vibrational modes, transverse vibrational modes are only supported by solids and not by liquids. Hence, the transverse vibrational mode instability of the 2D electron Wigner crystal is to signal the onset of its melting. The PF model shows numerically that this is indeed the case---the transverse mode breaks down as $T$ increases while the longitudinal (plasmon) mode remains unaffected. As such, the derivative of pressure (caused by plasma oscillations) over $T$ should satisfy the well-defined Clausius-Clapeyron equation (see, e.g., Ref.\cite{Chandler}) representative of the first-order 'solid-liquid' phase transition (melting) in the system. 

The PF electron crystallization theory leads to $\Gamma_0\!\approx\!3$, computed numerically for the electron Wigner crystal at melting~\cite{PF1974}. In the case of an arbitrary particle of charge $\pm Ze$ ($e\!=\!|e|$) and mass $M$ (such as our quaternion, in which case $Z=2$), it follows from the general definition above that $\Gamma_0\!\approx\!3M/(mZ^2)$, where $m$ is the free electron mass of the PF model. Then~\cite{PF1974}, the zero-$T$ crystallization critical surface density scaling unit is 
\begin{equation}
n_c=\frac{1}{\pi a_B^2\Gamma_0^2}\approx7\times10^{15}\,\mbox{cm}^{-2}
\label{nc}
\end{equation}
with $a_B\!=\!\hbar^2\!/(2me^2)\!=\!0.529/2\;\mbox{\AA}$, the 2D Bohr radius. The critical temperature scaling unit, given under classical energy equipartition by $\Gamma_0\!=\!(\pm Ze)^2\sqrt{\pi n_c}/(k_BT_c)$, equals 
\begin{equation}
k_BT_c=\frac{2Ry}{\Gamma_0^2}\approx6\left(\!\frac{mZ^2}{M}\right)^{\!\!2}\,\mbox{eV}
\label{Tc}
\end{equation}
with $Ry\!=\!e^2/(2a_B)\!=\!27.25$~eV, the 2D Rydberg constant.

\begin{figure}[t]
\includegraphics[width=0.48\textwidth]{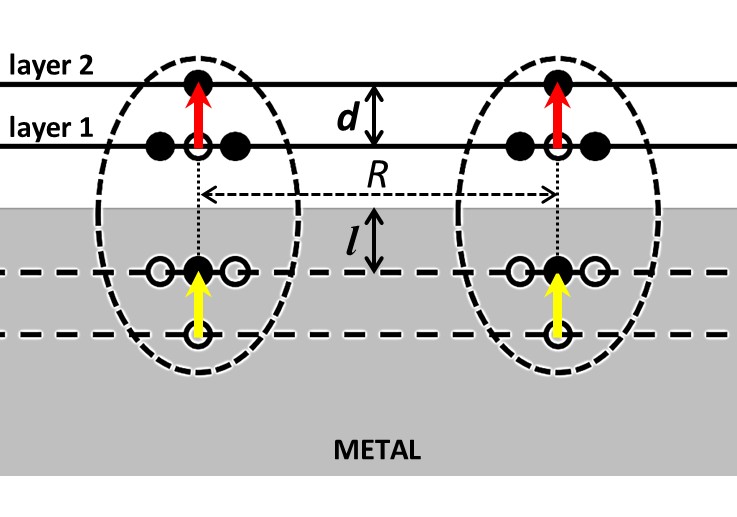}\vskip-0.5cm
	\caption{Schematic of the dipole-dipole interactions between the two positively charged quaternions (see Appendix B for details). In-plane dipoles (red) repel each other, whereas out-of-plane dipoles (red and yellow) attract.}
	\label{fig2}
\end{figure}

Ultrathin finite-thickness metal and semiconductor films with nanometer-scale thicknesses, of which bilayer semiconductors are a representative example, are known to exhibit peculiar physical behaviors that are fundamentally different from those of both 3D bulk materials and atomically thin 2D monoloayers. Such structures belong to the class of transdimensional (TD) quantum materials, an intermediate one between 2D and 3D materials~\cite{BondShal2017,BoltShal2019,Rivera2016}. Here, the strong vertical quantum confinement enhances the inter-particle interaction coupling making it strongly nonlocal with the degree of nonlocality controlled by the film thickness~\cite{BondMoShal2018,Bond2019,BondMoShal2020,BondAdh2021}. Such TD materials provide a promising route for light–matter interaction tailoring~\cite{AdhBond2021,Shah2022,BiBond2023,Salihoglu2023,BondPCCP2023,Bond2023,Mike2024,BiBond2025,Firoz2026,Taiwan2026,Bond2026}, electron correlation control~\cite{BondNL2026,DasSciAdv2024} and manipulation~\cite{RoadmapOMEX,RoadmapACSPhot}. 

\begin{figure}[t]
	\includegraphics[width=0.48\textwidth]{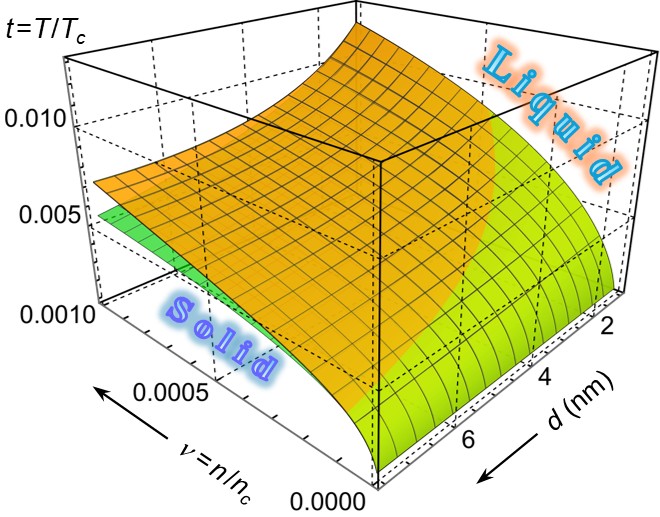}
	\caption{Dimensionless quaternion melting surfaces calculated from Eqs.~(\ref{F})-(\ref{Vdd}) for the quaternion dipole-dipole interaction sketched in Fig.~\ref{fig2} with $l\!=\!2$~nm (red), $10$~nm (yellow), and with no dipole-dipole interaction included (green). See text for details.}
	\label{fig3}
\end{figure}

For semiconductor bilayers of thickness $d$ separated and surrounded by a dielectric, and populated with particles (quasiparticles) carrying charge $\pm Ze$ as sketched in Fig.~\ref{fig1}, the PF ratio is
\begin{equation}
	\Gamma=\frac{\langle V_{K\!R}\rangle}{\langle K\rangle}.
	\label{PFratio}
\end{equation}
Here
\begin{equation}
	V_{K\!R}(\rho)=\frac{(Ze)^2\pi}{(\varepsilon_1+\varepsilon_2)r_0}\left[H_{0}\Big(\frac{\rho}{r_0}\Big)-N_{0}\Big(\frac{\rho}{r_0}\Big)\right]
	\label{VKR}
\end{equation}
is the repulsive Keldysh-Rytova (KR) interaction potential~\cite{Keldysh1979} written in Gaussian units as a difference of the $0$-order Struve ($H_0$) and Neumann special functions, where $r_0\!=\!\varepsilon d/(\varepsilon_1+\varepsilon_2)$ is the charge screening length. This is the electrostatic repulsive interaction energy of a pair of charge carriers separated by the in-plane distance $\rho$ and confined vertically in the interior of the TD semiconductor film with the positive background permittivity $\varepsilon\!>\!\varepsilon_1,\varepsilon_2$ of superstrate and substrate dielectric material.

The mean bosonic kinetic energy per particle $\langle K\rangle$ can be calculated analytically for all $T$, by integrating over the 2D reciprocal space (see Appendix A), to yield
\begin{eqnarray}
\langle K\rangle=\frac{gM}{2\pi\hbar^2\beta^2n}\,\mbox{Li}_2\!\left[1\!-\exp\!\Big(\!\!-\!\frac{\!2\pi\hbar^2\!\beta n}{gM}\Big)\right]\nonumber\\
=k_BT_c\,\frac{gMt^2}{4m\nu}\,\mbox{Li}_2\!\left[1\!-\exp\!\Big(\!\!-\!\frac{\!4m\nu}{gMt}\Big)\right]\!,\label{K}
\end{eqnarray}
a quite different expression from that reported by one of us for fermions recently~\cite{BondNL2026}. Here, $\beta\!=\!1/k_BT$, $g$ is the particle's spin degeneracy, and the energy is written in terms of the 2nd-order polylogarithm function, where $\nu\!=\!n/n_c$ and $t\!=\!T/T_c$ are the boson surface density $n$ and temperature made dimensionless using $n_c$ and $T_c$ scaling units of Eqs.~(\ref{nc}) and (\ref{Tc}), respectively, for convenience.

\begin{figure}[t]
	\includegraphics[width=0.48\textwidth]{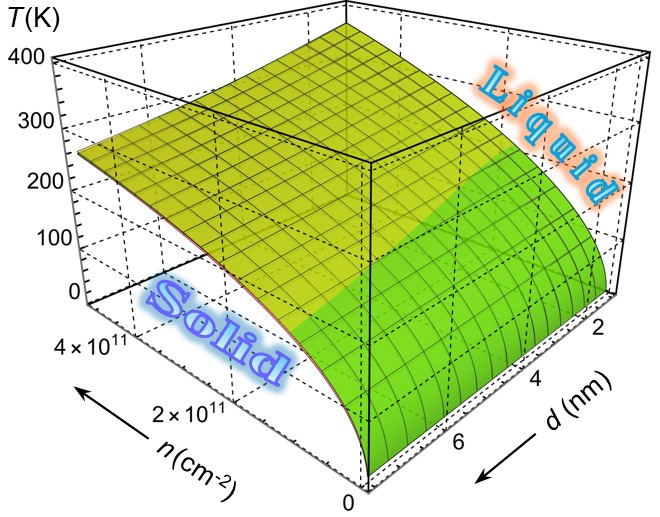}
	\caption{Same as in Fig.~\ref{fig3} plotted in physical units within the experimentally achievable range of quaternion surface density.}
	\label{fig4}
\end{figure}

Plugging Eqs.~(\ref{VKR}) and (\ref{K}) in Eq.~(\ref{PFratio}) leads to
\begin{equation}
	\frac{\Gamma}{\Gamma_0}=\frac{4mZ^2\nu F(d,\varepsilon,\varepsilon_{1,2})}{gMt^2\,\mbox{Li}_2\big\{1\!-\exp[-4m/(gMt)]\big\}},
	\label{PFratiogen}
\end{equation}
where
\begin{equation}
	F(d,\varepsilon,\varepsilon_{1,2})\!=\!\pi\Gamma_0\frac{H_{0\!}\big[\Gamma_0/(\bar{r}_0\sqrt{\nu})\big]\!-\!N_{0\!}\big[\Gamma_0/(\bar{r}_0\sqrt{\nu})\big]}{(\varepsilon_1+\varepsilon_2)\,\bar{r}_0}
	\label{F}
\end{equation}
is the dimensionless function of TD film parameters with $1/\bar{r}_0\!=\!(\varepsilon_1\!+\varepsilon_2)a_B/(\varepsilon d)$. Under the constraint $\Gamma/\Gamma_0\!=\!1$, just like for fermions~\cite{BondNL2026}, this gives the melting surface for the multiparticle TD bosonic system in the form
\begin{equation}
t=2Z\sqrt{\frac{m\nu F(d,\varepsilon,\varepsilon_{1,2})}{gM\,\mbox{Li}_2\big\{1\!-\exp[-4m/(gMt)]\big\}}},
\label{MeltingSurface}
\end{equation}
the transcendental equation in $(d,\nu,t)$-parameter space.

In the specific case of quaternions, Eq.~(\ref{VKR}) should be corrected for particle's structure factor, which can be approximated to first order by including the dipole moment of the quaternion and its image as shown in Fig.~\ref{fig2}. The function $F$ of Eq.~(\ref{F}) should then be redefined as follows
\begin{equation}
F(d,\varepsilon,\varepsilon_{1,2})\rightarrowtail F(d,\varepsilon,\varepsilon_{1,2})+\frac{V^Q_{dd}}{Z^2Ry},
\end{equation}
where the second term is responsible for the dipole-dipole interactions, which for quaternions ($Z\!=\!2$) is shown in Appendix~B to take the following form
\begin{equation}
\hskip-0.1cm\frac{V^Q_{dd}}{Ry}=\frac{2(d/a_B)^2\nu^{3/2}}{9\varepsilon\Gamma_0^3}\!\left\{\!1-\frac{2\varepsilon}{\nu^{3/2}\varepsilon_2}\!\left[\frac{\Gamma_0}{(2l+d)/a_B}\right]^{\!3}\right\}\!,\!\!\label{Vdd}
\end{equation}
where included is both in-plane dipole-dipole repulsion of two quaternions and their out-of-plane attraction to their respective image dipoles.

\begin{figure}[t]
	\includegraphics[width=0.48\textwidth]{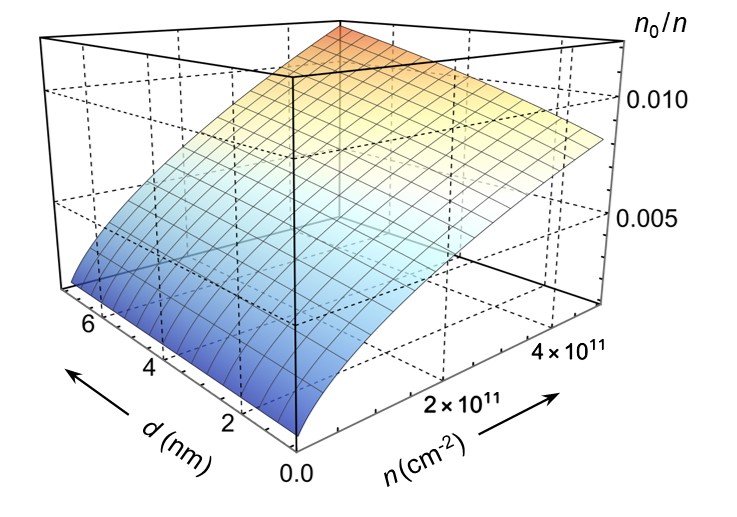}
	\caption{Quaternion condensate fraction calculated using Eq.~(\ref{lambdatransc}) for the material parameters described in the text, plotted as a function of bilayer thickness $d$ and experimentally relevant surface density $n$ of photoexcited quaternions.}
	\label{fig5}
\end{figure}

Figure~\ref{fig3} compares dimensionless quaternion melting surfaces calculated as given by Eqs.~(\ref{F})-(\ref{Vdd}) with dipole-dipole coupling included for $l\!=\!2$~nm (red), $10$~nm (yellow) as sketched in Fig.~\ref{fig2}, and with no dipole-dipole coupling present (green). In these calculations, we use material parameters typical of TMDC planar nanostructures shown in Fig.~\ref{fig1}. They are $\varepsilon\!=\!25$ (MoS$_2$ in-plane permittivity~\cite{TMDCepsilon}), $\varepsilon_1\!=\!5.87$ (bulk $h$-BN dielectric on top~\cite{ZSun2021}), and $\varepsilon_2\!=\!2\times5.87$ (effective permittivity of $h$-BN substrate to include metal background). For quaternions, we use $M\!=\!3m_e+m_h$ with $m_e\!=\!0.88$ and $m_h\!=\!0.74$ (in units of free electron mass) for electron and hole, respectively, as reported for negative quaternions observed recently in MoS$_2$ homobilayers through precision Zeeman shift measurements~\cite{QWan2026}, where the quaternion ground state was identified as Spin-1-triplet, in which case $g\!=\!3$. We see the totally different melting surface behavior in Fig.~\ref{fig3} as compared to that reported for TD electron (fermion) systems recently~\cite{BondNL2026}. For bosonic systems, the Wigner crystalization region is unbound on the high-density side. For structured bosons with permanent dipole moments, the dipole-dipole repulsion expands the crystallized phase domain towards higher $T_m$, however, this does not affect the light-induced quaternion systems, for which Fig.~\ref{fig4} shows no change for the same melting surfaces calculated in physical units for realistically achievable quaternion surface density domain.

\section{High-temperature superfluidity at melting}

Figures~\ref{fig3} and \ref{fig4} clearly show that the lowest energy aggregate state of the quaternion multiparticle system is the Wigner crystal state. The melting temperatures of this state increase with the surface density $n$ of light-excited quaternions and, as Fig.~\ref{fig4} shows, can reach $T_m\!\approx\!300\,$K for realistically achievable densities $n\!\approx\!3\times10^{11}\,$cm$^{-2}$ in homobilayers of thickness $d$ under 4~nm. Since quaternion binding energies are experimentally reported to be of the same order of magnitude as those of intralayer trions~\cite{ZSun2021}, and typical room-$T$ thermal fluctuation energies in 2D materials are known not to exceed $10\,$meV~\cite{Balandin}, the light-induced quaternion Wigner crystallization effect at elevated $T$ becomes quite a plausible scenario. With increase of $T$, when the Wigner crystal melts, the multiparticle bosonic system of quaternions should transition into the liquid aggregate state, which could be a superfluid at $T_m$ and perhaps a few K above. In the following, we attest this scenario computationally within the framework of the Bogoliubov canonical transformation Ansatz~\cite{Bogoliubov}.

\begin{figure}[t]
	\includegraphics[width=0.48\textwidth]{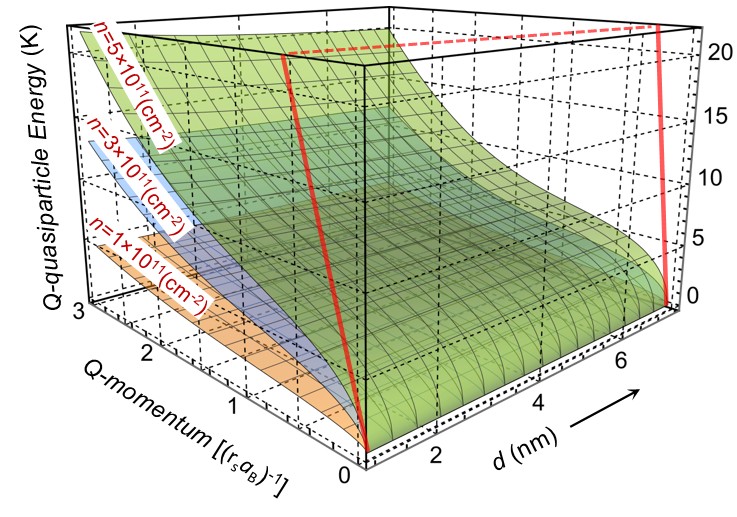}
	\caption{Quasiparticle dispersion surfaces calculated from Eq.~(\ref{epskappa}) for different densities $n$ of photoexcited quaternions and plotted as functions of bilayer thickness $d$ and dimensionless in-plane momentum defined in Eq.~(\ref{rs}). The straight red lines represent the linear asymptotics, whose slope indicates the critical velocity of the Landau superfluidity criterion~\cite{LandauStatPhys}.}
	\label{fig6}
\end{figure}

The fluid of charged bosons is generally described by the Hamiltonian that includes collective kinetic energy and repulsive pair potential interaction terms. Using the Bogoliubov canonical transformation technique, it is possible to transform this Hamiltonian to the diagonal form representative of the non-interacting ('dressed') quasiparticle system, for which the standard non-interacting boson distribution functions can be used to study its $T$-dependent properties. This was done by the authors of Ref.\cite{Tosi2001} in their comparative study of 3D and 2D structureless charged bosonic systems. Here, we do this for the ultrathin finite-thickness semiconductor bilayers hosting structured light-induced quaternion excitations with the KR repulsive interaction potential of Eq.~(\ref{VKR}), where $Z=2$. We neglect the dipole-dipole interaction (\ref{Vdd}), which is negligible within the experimentally relevant quaternion surface density range (Fig.~\ref{fig4}). This leads to the following 'dressed' quasiparticle energy in the in-plane momentum reciprocal space
\begin{equation}
\varepsilon_\textbf{k}=\varepsilon_\textbf{k}(n_0)=\sqrt{\!\left(\!\frac{\hbar^2k^2}{2M}\right)^{\!\!2}\!\!+\frac{n_0\hbar^2k^2V_\textbf{k}}{M}},
\end{equation}
which can be rescaled and conveniently made dimensionless by introducing the commonly used 2D parameter $r_s$ as follows~\cite{PF1974,Tosi2001}
\begin{equation}
r_s=r_s(n)=\frac{1}{a_B\sqrt{\pi n}},\;\;\;k=\frac{\kappa}{r_sa_B},
\label{rs}
\end{equation}
to give
\begin{equation}
\varepsilon_\kappa=\frac{\varepsilon_\textbf{k}}{Ry}=\varepsilon_\kappa(\lambda)=\frac{2m\kappa^2}{Mr_s^2}\sqrt{1+\frac{\lambda MV_\kappa}{\pi m\kappa^2}}.
\label{epskappa}
\end{equation}
In these equations
\begin{equation}
V_\textbf{k}=\frac{4\pi(2e)^2}{\varepsilon k\big[kd+(\varepsilon_1\!+\varepsilon_2)/\varepsilon\big]}
\label{Vk}
\end{equation}
is the Fourier image of the repulsive KR potential (\ref{VKR}) in the 2D reciprocal space~\cite{BondShal2017},
\begin{eqnarray}
V_\kappa=\frac{V_\textbf{k}}{a_B^2Ry}=\frac{a}{\kappa(\kappa+b)},\label{Vkappa}\\
a=\frac{32\pi r_s^2}{\varepsilon d/a_B},\;\;\;b=\frac{(\varepsilon_1\!+\varepsilon_2)r_s}{\varepsilon d/a_B}\hskip-0.5cm\nonumber
\end{eqnarray}
is its form rescaled in terms of Eq.~(\ref{rs}), and
\begin{eqnarray}
\lambda=\frac{n_0}{n}=1-\frac{1}{nS}\sum_{\textbf{k}\ne0}\!v_\textbf{k}^2=1-\frac{1}{2}\!\int_0^\infty\!\!\!\!\!d\kappa\kappa v_\kappa^2
\label{lambda}
\end{eqnarray}
is the BEC density fraction at $T\!=0\,$K~\cite{Tosi2001}, which in our case of Wigner crystallized quaternions becomes $T\!=\!T_m$, the Wigner crystal melting temperature (represented by the melting surfaces in Fig.~\ref{fig4}). Here, $S$ is the surface area of the sample and $v_\textbf{k}^2$ is one of the two mixing coefficients
\begin{eqnarray}
\left\{\!\!\begin{array}{ll}u_\textbf{k}^2\\[0.15cm]v_\textbf{k}^2\end{array}\!\!\right\}=\pm\frac{1}{2}\left[1\pm\frac{1}{\varepsilon_\textbf{k}}\!\left(\!\frac{\hbar^2k^2}{2M}+n_0V_\textbf{k}\!\right)\right]\label{coeff}\\
=\frac{m\kappa^2}{2M r_s^2\varepsilon_\kappa}\left(\!1\pm\frac{M r_s^2\varepsilon_\kappa}{2m\kappa^2}\right)^{\!\!2}=\left\{\!\!\begin{array}{ll}u_\kappa^2\\[0.15cm]v_\kappa^2\end{array}\!\!\right\},\nonumber\\
u_\textbf{k}^2-v_\textbf{k}^2=u_\kappa^2-v_\kappa^2=1\hskip1.2cm\nonumber
\end{eqnarray}
of the Bogoliubov canonical transformation technique. 

\begin{figure}[b]
	\includegraphics[width=0.48\textwidth]{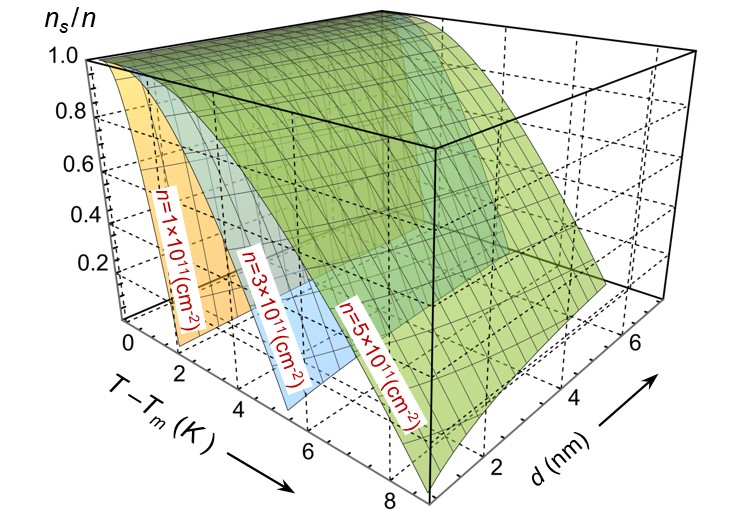}
	\caption{Quaternion quasiparticle superfluid fractions as given by Eq.~(\ref{ns}) for the material parameters described in the text, plotted as functions of temperature difference $T\!-\!T_m$ and bilayer thickness $d$ for a few experimentally relevant $n$ values of photoexcited quaternions, with $T_m$ shown in Fig.~\ref{fig4}.}
	\label{fig7}
\end{figure}

More explicitly, with Eqs.~(\ref{epskappa})-(\ref{Vkappa}) and (\ref{coeff}) taken into account, the BEC density fraction (\ref{lambda}) takes the form of the trascendental equation as follows
\begin{eqnarray}
	\lambda=\frac{n_0}{n}=1-\frac{1}{8}\!\int_0^\infty\!\!\!\!\!d\kappa\kappa\frac{\left[1-\sqrt{1\!+\!\lambda f(\kappa)}\,\right]^{2}}{\sqrt{1\!+\!\lambda f(\kappa)}}\,,\label{lambdatransc}\\
	f(\kappa)=\frac{Ma}{\pi m\kappa^3(\kappa+b)}\hskip1.75cm\nonumber
\end{eqnarray}
with $a$ and $b$ quantities defined by Eq.~(\ref{Vkappa}). The solution to this equation is necessary to calculate the superfluid fraction $n_s/n$ given by (see, e.g., Ref.~\cite{LandauStatPhys})
\begin{eqnarray}
\frac{n_s}{n}=1-\frac{1}{2MnS}\sum_{\textbf{k}\ne0}\hbar^2k^2\!\left[-\frac{dn_B(\varepsilon_\textbf{k})}{d\varepsilon_\textbf{k}}\right]_{T\ge T_m}\label{ns}\\
=1-\frac{m\bar{\beta}}{Mr_s^2}\!\int_0^\infty\!\!\!d\kappa\frac{\exp(\bar{\beta}\varepsilon_\kappa)}{\left[\exp(\bar{\beta}\varepsilon_\kappa)-1\right]^2},\hskip1cm\nonumber\\
\bar{\beta}=\frac{Ry}{k_B(T-T_m)}\ge0\hskip2cm\nonumber
\end{eqnarray}
with $\varepsilon_\kappa\!=\!\varepsilon_\kappa(\lambda)$ out of Eq.~(\ref{epskappa}). This completes the theoretical groundwork, opening the door to computational analysis of quaternion superfluidity.

Figure~\ref{fig5} shows the quaternion condensate fraction calculated from Eq.~(\ref{lambdatransc}) with the material parameters used for Figs.~\ref{fig3} and \ref{fig4} as described above. Even though the quaternion condensate fraction does not exceed $1\,\%$, Fig.~\ref{fig6}, which shows the quaternion quasiparticle dispersion given by Eq.~(\ref{epskappa}), reveals that the Landau criterion for superfluidity (stating that any quasiparticle dispersion not touching the abscissa at the origin leads to superfluidity~\cite{LandauStatPhys}) is satisfied. Geometrically, the tangent line to the quasiparticle dispersion at the origin (shown by the straight red lines in Fig.~\ref{fig6}) must have a non-zero minimum slope so that excitations do not appear and the superfluid flow does not slow down. As a counterexample, the dispersion relation of a normal non-interacting massive particle system is quadratic near zero momentum, the tangent line to the dispersion curve at the origin has zero slope, and the system exhibits no superfluidity.

Figure~\ref{fig7} presents the quaternion quasiparticle superfluid fractions calculated from Eq.~(\ref{ns}) for the same material parameters as before, plotted as functions of the temperature difference $T\!-\!T_m$ and bilayer thickness $d$ for three experimentally relevant densities $n$ of photoexcited quaternions (quaternion Wigner crystal melting temperature $T_m$ can be found from melting surfaces in Fig.~\ref{fig4}). While the $d$ dependence is relatively modest, the superfliud fraction decreases rapidly as the $T-T_m$ difference increases. However, higher quaternion densities $n$ (which can be controlled by doping or excitation light intensity) provide a wider temperature window with $n_s\!=\!n$, over which this maximal superfluid fraction persists. The superfluid temperature window ranges from $1$ to $4\,$K above $T_m$ (which itself can reach $300\,$K as discussed above and can be seen in Fig.~\ref{fig4}) for experimentally achievable density $n\sim(1-5)\!\times\!10^{11}\,$cm$^{-2}$ of photoexcited quaternions. 

\section{Conclusion}

In summary, we present a theoretical study of the interplay between Wigner crystallization and superfluidity for compound charged bosonic electron-hole complexes---the quaternions recently observed and analyzed experimentally in TMDC homobilayers placed in close proximity to a metallic surface~\cite{ZSun2021,QWan2026}. We identify the crystal-liquid phase transition by directly calculating the melting surface in the experimentally relevant parameter space of quaternion sheet density $n$ and bilayer thickness $d$. We then use the Bogoliubov canonical transformation technique to study the effect of quaternion superfluidity in the vicinity of $T_m$, the quaternion Wigner crystal melting temperature. We show that for $n\!\sim\!10^{11}\,$cm$^{-2}$ at melting, the quaternion quasiparticle dispersion fulfills the Landau superfluidity criterion, while $T_m$ itself can reach $300\,$K for experimentally achievable $n\!\approx\!3\times10^{11}\,$cm$^{-2}$ of photoexcited quaternions. Given that the quaternion binding energy can be tuned beyond that of intralayer trions~\cite{ZSun2021} and room-$T$ thermal fluctuations in 2D materials typically stay below $10\,$meV~\cite{Balandin}, our theory points to high-$T$ quaternion superfluidity---and, as a consequence, high-$T$ quaternion superconductivity under an applied external voltage---as a plausible scenario. We conclude that doubly charge bosonic quaternion complexes in metal-proximal semiconductor TMDC bilayers offer a novel experimental platform for exploring non-BCS, light-induced, high-$T$ superconductivity.

~\\

 \section{Acknowledgement}
The authors acknowledge support from the U.S. Army Research Office under Award No. W911NF2410237.

\appendix

\begin{widetext}

\section{Mean kinetic energy per particle for a bosonic many-particle system}\label{AA}

For optically dense planar finite-thickness nanostructures in the TD regime, the electrostatic interaction potential of charge carriers confined is stronger than that in a homogeneous medium with the same dielectric permittivity due to the increased field contribution from outside dielectric environment with lower dielectric constant. This interaction is associated with the KR electrostatic interaction potential~\cite{Keldysh1979}, in which the thickness $d$ represents the size of the vertical electron confinement region, while the vertical coordinate ($z$-coordinate) dependence is gone. This corresponds to the effective dimensionality reduction from 3D to 2D, both in the coordinate space and in the momentum (reciprocal) space. Therefore, all sums and integrals over the momentum space presented below are 2D, and they are calculated using the standard statistical physics ansatz~\cite{LandauStatPhysP1}
\begin{equation}
	\sum_{\textbf{k}\,\in\,1st\,B.Z.}\!\!\!\!\!\!\!\cdots=\frac{S}{(2\pi)^2}\!\int\!d\textbf{k}\cdots=\frac{S}{(2\pi)^2}2\pi\!\!\int\!dkk\cdots
	=\frac{S}{2\pi}\!\int_0^{\infty}\!\!\!\!\!d\epsilon\frac{k}{d\epsilon/dk}\cdots,
	\label{ansatz}
\end{equation}
where summation is over the first Brillouin zone of an in-plane isotropic 2D electron system of surface area $S$. With this, the mean kinetic energy per bosonic particle takes the following form
\begin{equation}
	\langle K\rangle=\frac{g}{\langle N\rangle}\sum_{\textbf{k}\,\in\,1st\,B.Z.}\!\!\!\epsilon(\textbf{k})n_B(\textbf{k})=
	\frac{g}{2\pi n}\!\int_0^{\infty}\!\!\!\!\!d\epsilon\frac{k\epsilon}{d\epsilon/dk}n_B(\epsilon)\,.
	\label{meanK}
\end{equation}
Here,
\begin{equation}
	\langle N\rangle=g\hspace{-0.7cm}\sum_{~~~~~\textbf{k}\,\in\,1st\,B.Z.}\hspace{-0.7cm}n_B(\textbf{k})
	\label{meanN}
\end{equation}
is the mean number of particles (electrons) in the system (the $g$ factor is to account for the boson spin degeneracy),
\begin{equation}
	n_B(\textbf{k})=\frac{1}{e^{\beta[\epsilon(\textbf{k})-\mu]}-1},\;\;\;\beta=\frac{1}{k_BT}
	\label{nF}
\end{equation}
is the Bose-Einstein distribution function with chemical potential $\mu$ to represent a many-particle bosonic system with in-plane quasimomentum $\textbf{k}$, effective mass $M$, and kinetic energy
\begin{equation}
	\epsilon(\textbf{k})=\frac{\hbar^2k^2}{2M},
	\label{ek}
\end{equation}
and
\begin{equation}
	n=\frac{\langle N\rangle}{S}
	\label{n}
\end{equation}
is the surface density of bosons in the system. Note that, as we treat the charged-boson repulsive interaction energy separately, using the non-interacting boson distribution function for mean kinetic energy evaluation in our many-particle interacting boson system is correct and totally legitimate.

Using the ansatz (\ref{ansatz}) together with Eqs.~(\ref{nF}) and (\ref{ek}) in Eq.~(\ref{meanN}) gives
\begin{equation}
	\langle N\rangle=g\frac{S}{(2\pi)^2}2\pi\frac{M}{\hbar^2}\int_{0}^{\infty}\!\!\!\frac{d\epsilon}{e^{\beta(\epsilon-\mu)}-1},
	\label{N1}
\end{equation}
which after the substitution of variables
\begin{equation}
	z=\beta(\epsilon-\mu)
	\label{substitution}
\end{equation}
becomes
\begin{equation}
	\langle N\rangle=\frac{gSM}{2\pi\hbar^2\beta}\int_{-\beta\mu}^{\infty}\frac{dz}{e^{z}-1}.
	\label{N2}
\end{equation}
The substitution $e^z\!=t$ solves the integral, yielding
\begin{equation}
\int_{-\beta\mu}^{\infty}\frac{dz}{e^{z}\!-1}=\!\int_{e^{-\beta\mu}}^{\infty}\!\!\!\!\!dt\,\frac{1}{t(t-1)}=\!\int_{e^{-\beta\mu}}^{\infty}\!\!\!\!\!dt\,\Big(\frac{1}{t-1}-\frac{1}{t}\Big)=-\mbox{Ln}\big(e^{-\beta\mu}\!-1\big)+\mbox{Ln}\big(e^{-\beta\mu}\big)=-\mbox{Ln}\big(1-e^{\beta\mu}\big),
\label{identity}
\end{equation}
where Ln stands for the complex logarithm function. For $\langle N\rangle$ of Eq.~(\ref{N2}) to be real and positive, this function must be real and negative, which can be seen being the case if and only if $\mu<0$, leading in view of Eqs.~(\ref{N2}) and (\ref{identity}) to $n$ of Eq.~(\ref{n}) as follows
\begin{equation}
n=-\frac{gM}{2\pi\hbar^2\beta}\ln\!\big(1-e^{\beta\mu}\big),\;\;\;\mu<0,
\label{nfinal}
\end{equation}
whence
\begin{equation}
\mu=\frac{1}{\beta}\ln\!\big(1-e^{-x}\big),\;\;\;x=\frac{2\pi\hbar^2\beta n}{gM}=-\ln\!\big(1-e^{\beta\mu}\big),
\label{mu}
\end{equation}
accordingly. One can also see here that $\mu\rightarrow0$ being negative as $\beta\rightarrow+\infty$ (or $T\rightarrow0$).

To obtain the mean kinetic energy per particle for a bosonic many-particle system, one starts from Eq.~(\ref{meanK}) and uses Eq.~(\ref{mu}) to write
\begin{equation}
	\langle K\rangle=\frac{gM}{2\pi\hbar^2n}\!\int_{0}^{\infty}\!\!\!d\epsilon\,\frac{\epsilon}{e^{\beta(\epsilon-\mu)}-1}=\frac{\beta}{x}\!\int_{0}^{\infty}\!\!\!d\epsilon\,\frac{\epsilon}{e^{\beta(\epsilon-\mu)}-1}.
	\label{K1}
\end{equation}
With $\mu<0$, after the substitution $\epsilon\!=\!t/\beta$, this leads to the real positive energy value
\begin{equation}
\langle K\rangle=\frac{1}{\beta x}\!\int_{0}^{\infty}\!\!\!dt\,\frac{t}{e^{t-\beta\mu}-1}=\frac{1}{\beta x}\mbox{Li}_2(e^{\beta\mu})=\frac{1}{\beta x}\mbox{Li}_2(1-e^{-x}),
	\label{K2}
\end{equation}
where
\begin{equation}
\mbox{Li}_2(z)=\!\int_{0}^{\infty}\!\!\!dt\,\frac{t}{e^{t}/z-1}=\sum_{k=1}^{\infty}\frac{z^k}{k^2},\;\;\;|z|<1
\label{Li2}
\end{equation}
is the dilogarithm function. From here, the high-$T$ ($x\!\sim\!\beta\!\rightarrow\!0$) and low-$T$ ($x\!\sim\!\beta\!\rightarrow\!\infty$) approximations can be obtained as well. They are
\begin{equation}
\langle K\rangle(T\!\rightarrow\!\infty)=\langle K\rangle(x\!\sim\!\beta\!\rightarrow\!0)\approx\frac{1}{\beta x}\sum_{k=1}^{\infty}\frac{(1-1+x)^k}{k^2}=\frac{1}{\beta x}\sum_{k=1}^{\infty}\frac{x^k}{k^2}\approx\frac{1}{\beta x}\,x=\frac{1}{\beta}=k_BT
\label{KhighT}
\end{equation}
(in agreement with the law of energy equipartition of classical statistical mechanics), and using the well-known value $\zeta(2)=\pi^2/6$ of the $\zeta$-function $\zeta(z)=\sum_{k=1}^{\infty}(1/k^{z})$,
\begin{equation}
\langle K\rangle(T\!\rightarrow\!0)=\langle K\rangle(x\!\sim\!\beta\!\rightarrow\!\infty)\approx\frac{1}{\beta x}\sum_{k=1}^{\infty}\frac{1}{k^2}=\frac{\zeta(2)}{\beta x}=\frac{\pi^2}{6\beta x}=\frac{\pi g M}{12\hbar^2\beta^2n}=\frac{\pi g M}{12\hbar^2n}(k_BT)^2,
\label{KlowT}
\end{equation}
respectively.

\section{Dipole-dipole interactions of quaternions}

Taking the negative quaternion first (see Fig.~\ref{fig1}) and denoting the positive charge as $e=|e|$, the positive and negative charge distribution centers as $\textbf{R}_+$ and $\textbf{R}_-$, respectively, the bottom-layer hole radius-vector as $\textbf{r}_h$ and the top-layer electron radius-vector as $\textbf{r}_e$ (both relative to the quaternion center of mass), one obtains the negative quaternion dipole moment as follows
\begin{equation}
\textbf{d}_{Q^-}=e\big(\textbf{R}_+-\textbf{R}_-\big)=e\Big[\frac{e\textbf{r}_h}{e}-\frac{-e(2\textbf{r}_h+\textbf{r}_e)}{-3e}\Big]=\frac{e}{3}(\textbf{r}_h-\textbf{r}_e)=\frac{e}{3}\Big[-\textbf{e}_z\frac{m_e}{M}d-\textbf{e}_z\frac{m_h+2m_e}{M}d\Big]=-\textbf{e}_z\frac{ed}{3}.
\label{dQ-}
\end{equation}
Here, it is taken into account that $\textbf{r}_h=-\textbf{e}_zm_ed/M$, $M=3m_e+m_h$, and $\textbf{r}_e=\textbf{e}_z(m_h+2m_e)d/M$, respectively, with $\textbf{e}_z$ being a unit vector directed vertically upward.

Similarly, for the positive quaternion (Fig.~\ref{fig2}), with $\textbf{r}_h=\textbf{e}_z(2m_h+m_e)d/M$ and $\textbf{r}_e=-\textbf{e}_zm_hd/M$ now representing the top-layer hole and bottom-layer electron radius-vectors relative to the quaternion center of mass, one has
\begin{equation}
	\textbf{d}_{Q^+}=e\big(\textbf{R}_+-\textbf{R}_-\big)=e\Big[\frac{e(2\textbf{r}_e+r_h)}{3e}-\frac{-e\textbf{r}_e}{-e}\Big]=\frac{e}{3}(\textbf{r}_h-\textbf{r}_e)=\frac{e}{3}\Big[\textbf{e}_z\frac{2m_h+m_e}{M}d-(-\textbf{e}_z\frac{m_h}{M}d)\Big]=\textbf{e}_z\frac{ed}{3}
\end{equation}
as it should be and can merely be obtained by reversing the sign of Eq.~(\ref{dQ-}).

The interaction energy of the two distantly separated electrostatic dipoles $\textbf{d}_1$ and $\textbf{d}_2$ in vacuum is given by
\begin{equation}
U(\textbf{r})=\frac{1}{r^3}\Big[\textbf{d}_1\cdot \textbf{d}_2-3(\textbf{d}_1\cdot\textbf{n})(\textbf{d}_2\cdot\textbf{n})\Big]
\end{equation}
(Gaussian units), where $\textbf{r}=|\textbf{r}|\textbf{n}=r\textbf{n}$ is the vector connecting the centers of the dipoles. This can be seen to lead to the repulsive and attractive interaction for parallel and collinear relative dipole orientation, respectively. Both of them are present in our case as sketched in Fig.~\ref{fig2} for the positive quaternions. The former is the direct dipole-dipole repulsion of two quaternions and the latter is their attraction to their respective image dipoles. The total quaternion dipole-dipole interaction can then be evaluated by adding the repulsive and attractive terms together to obtain
\begin{equation}
V^Q_{dd}=\Big(\frac{ed}{3}\Big)^{\!2}\Big[\frac{1}{\varepsilon R^3}-\frac{2}{\varepsilon_2{(2l+d)^3}}\Big]=\frac{(ed)^2}{9\varepsilon R^3}\left[1-\frac{2\varepsilon}{\varepsilon_2}\left(\!\frac{R}{2l+d}\!\right)^{\!3}\right]=\frac{(ed)^2(\pi n)^{3/2}}{9\varepsilon}\left[1-\frac{2\varepsilon}{\varepsilon_2(\pi n)^{3/2}(2l+d)^3}\right],
\label{VQdd}
\end{equation}
where $\varepsilon$ is the effective in-plane dielectric constant of the bilayer, $\varepsilon_2$ is that of the substrate with metal included (as shown in Fig.~\ref{fig1}), and the in-plane dipole-dipole distance $R$ is expressed in terms of the sheet density $n=1/(\pi R^2)$ of quaternions. In dimensionless units with $\nu=n/n_c$, where $n_c=1/(\pi a_B^2\Gamma_0^2)$ and $Ry=e^2/(2a_B)$ as introduced in the main text, one than has
\begin{equation}
\frac{V^Q_{dd}}{Ry}=\frac{2(d/a_B)^2}{9\varepsilon\Gamma_0^3}\,\nu^{3/2}\left\{1-\frac{2\varepsilon}{\nu^{3/2}\varepsilon_2}\left[\frac{\Gamma_0}{(2l+d)/a_B}\right]^{3}\right\}.
\label{VQddnodim}
\end{equation}

\end{widetext}

\end{document}